\documentclass[aps,pra,reprint,superscriptaddress,nofootinbib,floatfix,longbibliography]{revtex4-2}
\usepackage[T1]{fontenc}
\usepackage{amsmath,amssymb,bm,graphicx,booktabs,microtype}
\usepackage{lmodern,needspace}
\usepackage[hidelinks]{hyperref}
\newcommand{\ket}[1]{|#1\rangle}
\newcommand{\bra}[1]{\langle#1|}
\begin{document}
\title{Dark Fragment Sizes from Blockade-Organized Quantum Interference in~Rydberg~Atom~Arrays}
\author{Dan-Bo Zhang}
\email{dbzhang@m.scnu.edu.cn}
\affiliation{School of Physics, South China Normal University, Guangzhou 510006, China}
\begin{abstract}
Fragmentation is ubiquitous in classical and quantum systems, yet quantum dynamics allows amplitudes from distinct splitting and recombination histories to interfere.
Here we show that Rydberg blockade organizes these histories to produce \emph{dark fragment sizes} in a single uninterrupted quench of a chain. At certain times, specific allowed fragment lengths are strongly suppressed between well-populated neighboring sizes.
We construct a reduced configuration graph that predicts the times of local recombination zeros, and we show how surrounding atoms convert these zeros into finite-depth many-body minima.
A staggered phase imprinted on intermediate configurations modulates this interference, changing both the timing and the depth of the minima.
Furthermore, the size-four deficit survives finite van der Waals interactions and dynamical noise, remaining resolvable in finite-shot simulations with calibrated readout mitigation.
These results establish inclusive fragment-size statistics as a sensitive probe of blockade-organized many-body quantum interference.
\end{abstract}
\maketitle

\section{Introduction}\label{sec:intro}
Fragmentation occurs across physical scales, from mechanical fracture and fluid breakup to molecular dissociation, nuclear disassembly, and hadron production \cite{Mott1947,Villermaux2009,Bondorf1995,Andersson1983}. The numbers and sizes of the resulting pieces record the dynamics. While classical theories describe fragment statistics through incoherent splitting and joining rates \cite{Ziff1985,Cheng1988,Cheng1990}, quantum dynamics allows amplitudes from distinct fragmentation histories to interfere whenever they reach the same final configuration. Coherent control of molecular dissociation and collisions exploits this interference to steer product yields \cite{Brumer1986,Tannor1985,GarciaVela2015,Perreault2017,Devolder2021,Devolder2024}.
In high-energy physics, interference between indistinguishable production amplitudes has also been studied through Bose--Einstein correlations in string fragmentation \cite{AnderssonRingner1998}.
When only fragment sizes are recorded, the measured distribution sums probabilities over many final configurations and spatial positions.
Can interference between histories leading to the same configuration leave a discernible imprint on this inclusive distribution?

\begin{figure}[!t]
\centering\includegraphics[width=\columnwidth]{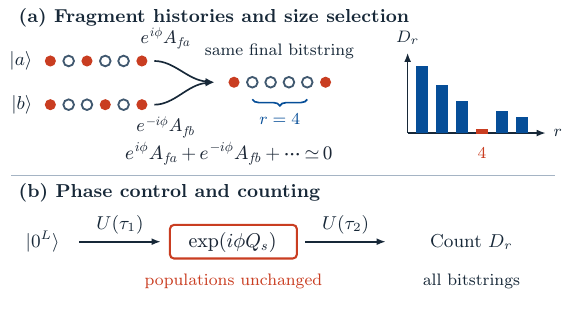}
\caption{\textbf{Coherent fragmentation and inclusive readout.}
(a) The configurations $\ket a=\ket{101001}$ and $\ket b=\ket{100101}$ can both reach $\ket f=\ket{100001}$ by de-exciting the interior Rydberg atom. The pulse multiplies their contributions $A_{fa}$ and $A_{fb}$ to the final amplitude by $e^{i\phi}$ and $e^{-i\phi}$, respectively. The dots denote other contributions.
Filled and open circles denote Rydberg and ground states, respectively, and the bracket highlights a fragment of size $r=4$.
(b) The phase pulse between drives preserves configuration probabilities. Here $Q_s$ counts excitations on odd sites minus those on even sites, and $D_r$ is the mean number of size-$r$ fragments per shot.}
\label{fig:concept}
\end{figure}

Programmable quantum simulators provide both precise control over these histories and site-resolved access to their final configurations. In Rydberg atom arrays \cite{Bernien2017,Ebadi2021,Browaeys2020}, atomic positions remain fixed while contiguous intervals of ground-state atoms act as fragments that split and rejoin via Rydberg excitation and de-excitation. Under Rydberg blockade, exciting an atom inhibits nearby excitations, which restricts subsequent splitting and recombination paths and couples the histories of neighboring fragments.
This experimental setup allows us to examine how coherent recombination shapes the many-body size distribution and to ask how its effects can be distinguished from those of the blockade constraint alone.

In this work, we predict \emph{dark fragment sizes} in a single quench. We call a length dark when fragments of that length become temporarily rare while fragments one site shorter and one site longer remain abundant. These deficits survive inclusive summation over all fragment positions and microscopic outputs.
We trace this size selectivity to Rydberg blockade by analyzing the allowed spin-flip sequences and constructing a reduced configuration graph that predicts local recombination zeros.
Incorporating the surrounding atoms then accounts for the residual minimum depth observed in the many-body signal.

To modulate the interference between these pathways, we apply a staggered phase pulse that preserves the configuration probabilities. Averaging the counts over this phase weakens the size-four suppression even after we reoptimize the readout time. In the ideal blockade model, tuning the phase can also increase the yield of neighboring sizes at a given suppression. We further demonstrate that the size-four deficit survives finite van der Waals interaction tails and remains resolvable in finite-shot simulations subject to dynamical noise and calibrated readout reconstruction. These results concern coherent real-space domain fragmentation, a phenomenon distinct from the fragmentation of Hilbert space into disconnected sectors \cite{Sala2020,Khemani2020}.

\section{Model and fragment-size statistics}\label{sec:model}

\subsection{Rydberg blockade and quench protocol}\label{sec:protocol}
Setting $\hbar=1$, we label the atomic ground and Rydberg states by $\ket0$ and $\ket1$, and define the Rydberg projector $n_j=\ket1_j\bra1=(1-Z_j)/2$ and half Rabi frequency $g=\Omega/2$. The Hamiltonian of an open, equally spaced one-dimensional array of $L$ sites labeled by $j=1,\ldots,L$ is
\begin{equation}
H_R=-g\sum_jX_j-\Delta\sum_jn_j+
\sum_{i<j}\frac{V_1 n_i n_j}{|i-j|^6}.
\label{eq:ryd}
\end{equation}
Here $\Delta$ is the detuning, $V_1$ and $V_2=V_1/64$ are the nearest- and next-nearest-neighbor interactions, and $X_j,Z_j$ are Pauli operators.
In the strong nearest-neighbor blockade regime, $V_1\gg g$, adjacent excitations are far off resonance \cite{Jaksch2000,Lukin2001,Urban2009,Gaetan2009}. At resonance, neglecting longer-range interactions and projecting onto the subspace with no adjacent excitations yields the constrained PXP Hamiltonian
\begin{equation}
H_P=-g\sum_jP_{j-1}X_jP_{j+1},\qquad P_j=1-n_j,
\label{eq:pxp}
\end{equation}
with open-boundary padding $P_0=P_{L+1}=1$. We denote the same Hamiltonian on an open chain of $M$ sites by $H_{P,M}$. Pure PXP dynamics neglects laser detuning, longer-range interaction tails, and virtual blockade violations. For the local dynamics to follow $H_P$ over a finite time $t$, the associated phase accumulations must remain small, roughly $|\Delta|t\ll1$, $V_2t\ll1$, and $(g^2/V_1)t\ll1$, alongside $V_1\gg g$. These conditions represent local scale estimates and do not give a uniform-in-$L$ error bound. Notably, increasing $V_1/g$ alone does not guarantee convergence to the PXP limit in a one-dimensional chain because $V_2/g$ grows proportionally. Retaining all pairwise interactions in Eq.~\eqref{eq:ryd} thus allows us to separately assess the impact of long-range diagonal energy tails and finite blockade.

We switch on the drive from the all-ground state $\ket{0^L}$. To modulate the interference between fragmentation histories, we can interrupt this quench with a staggered phase pulse.

As illustrated in Fig.~\ref{fig:concept}(b), our three-stage protocol prepares the final state
\begin{equation}
\ket{\psi_f}=U(\tau_2)e^{i\phi Q_s}U(\tau_1)\ket{0^L},
\quad Q_s=\sum_j(-1)^{j+1}n_j,
\label{eq:protocol}
\end{equation}
where $U(\tau)=e^{-i(H/g)\tau}$ and $\tau=gt$ is the dimensionless evolution time.
The staggered charge $Q_s$ counts excitations on odd sites minus those on even sites. In Secs.~\ref{sec:single} and \ref{sec:phase} we use $H=H_P$ and take the pulse to be instantaneous. Section~\ref{sec:noise} treats finite interactions.

Physically, the first drive $U(\tau_1)$ prepares a coherent superposition of fragment arrangements, the phase mask $e^{i\phi Q_s}$ imprints sublattice-dependent relative phases without altering configuration probabilities, and the second drive $U(\tau_2)$ recombines these pathways.
At $\phi=0$ the two drive intervals thus give a single quench $U(T)$ with $T=\tau_1+\tau_2$. At $\phi=\pi$ the pulse equals the excitation parity $\mathcal P_{\rm ex}=(-1)^{\hat K}$, where $\hat K=\sum_j n_j$ counts Rydberg excitations. Since each allowed flip changes the excitation number by one, $\mathcal P_{\rm ex} H_P\mathcal P_{\rm ex}=-H_P$ and the state becomes $\mathcal P_{\rm ex} U(\tau_1-\tau_2)\ket{0^L}$. This echo is exact for the ideal PXP Hamiltonian.

The staggered charge $Q_s$ can distinguish states sharing the same total excitation number $k$, since shifting a Rydberg separator to the opposite sublattice changes $Q_s$ by $\pm2$. The two configurations in Fig.~\ref{fig:concept}(a) thus acquire opposite phases despite both having three excitations. By contrast, a spatially uniform phase $e^{i\phi k}$ cannot distinguish configurations within the same $k$ sector, though it can modify interference between different $k$ sectors. Implementing the staggered mask requires independent phase control on the two sublattices \cite{Xiang2026}.

\begin{figure*}[t]
\centering\includegraphics[width=\textwidth]{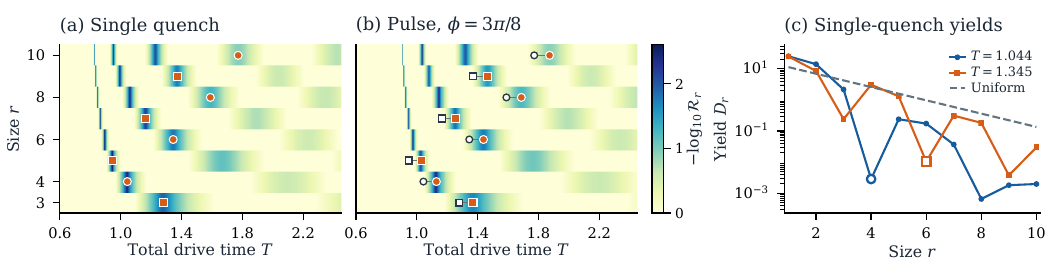}
\caption{\textbf{Dark fragment sizes in a single quench and under a staggered pulse.}
(a),(b) $\max(0,-\log_{10}\mathcal R_r)$ for $L=100$ in the PXP model, saturated at $2.6$. The ratio $\mathcal R_r=D_r/S_r$ compares the yield with its neighbors [Eq.~\eqref{eq:notch}]. A pulse at $\tau_1=0.15$ with $\phi=3\pi/8$ in (b) displaces the minima. Filled circles (even $r$) and squares (odd $r$) mark the lowest ratios with $S_r\ge0.02$ in $0.60\le T\le1.95$. Open symbols in (b) repeat the single-quench times from (a).
(c) Single-quench yields at the marked times for $r=4,6$ in (a). Open symbols identify the suppressed sizes. The dashed line gives the uniform average over allowed strings.}
\label{fig:pattern}
\end{figure*}

\subsection{Inclusive counts and neighboring yields}\label{sec:count}
We define a fragment as a maximal nonempty run of contiguous ground-state atoms. For an internal fragment, its size $r$ counts the zeros in the substring $1\,0^r\,1$, excluding the bounding Rydberg excitations. Creating an excitation inside a fragment splits the interval as $r=a+1+b$, where $a$ and $b$ count the remaining ground-state atoms to its left and right. For example, exciting the middle atom of the run in $1\,000\,1$ produces $1\,0\,1\,0\,1$. De-exciting the central Rydberg atom restores the three consecutive ground-state atoms and joins the two size-one fragments.

To treat internal and boundary intervals on equal footing, we append an inert zero marker to each end of every measured bitstring. A boundary-attached fragment thus includes its adjacent marker, and the all-ground vacuum state corresponds to a single fragment of size $L+2$. For a bitstring $z$, let $C_r(z)$ denote the number of size-$r$ fragments, and $N(z)=\sum_rC_r(z)$ the total fragment count. Under strict nearest-neighbor blockade, $N(z)=k(z)+1$, where $k(z)=\sum_jz_j$ is the eigenvalue of $\hat K$ on $\ket z$.
Treating $C_r$ as a diagonal operator, we measure $D_r=\langle\psi_f|C_r|\psi_f\rangle$, the mean number of size-$r$ fragments per shot.
In our protocol, all measured bitstrings, including those with blockade violations under Eq.~\eqref{eq:ryd}, enter the inclusive count without postselection.

To quantify a yield deficit relative to its immediate neighbors, we define the ratio
\begin{equation}
\mathcal R_r=\frac{D_r}{S_r},\qquad
S_r=\sqrt{D_{r-1}D_{r+1}}.
\label{eq:notch}
\end{equation}
The geometric mean $S_r$ interpolates the neighboring yields exactly for a locally exponential size distribution. A dark size requires strong suppression ($\mathcal R_r\ll1$) with appreciable neighboring support $S_r$. We use $r\ge2$ and $S_r>0$. A branch is a local minimum of $\mathcal R_r$ in time followed as a parameter varies.

Without interactions ($V_1=0$), resonantly driven independent spins have identical excitation probabilities $p$ on both sublattices, giving
\begin{equation}
 \Pr(1\,0^r\,1)=p^2(1-p)^r.
 \label{eq:free}
\end{equation}
This is the probability of the pattern at one specified position. Given an excited left endpoint, the normalized gap distribution is instead $p(1-p)^r$ for $r\ge0$ and $p>0$. Both are geometric in $r$. Including the two marked ends still gives $\mathcal R_r\ge1$ away from the largest sizes (Appendix~\ref{app:counting}). The uniform ensemble of strings obeying nearest-neighbor exclusion likewise has a geometric distribution of internal gaps in the infinite chain. Neither reference exhibits a dark size.

\section{Dark fragment sizes following a single quench}\label{sec:single}
We first let the chain evolve without a pulse. In Fig.~\ref{fig:pattern}(a), narrow minima occur at different times for different lengths. At $T\simeq1.044$ the size-four yield is only about $1/250$ of the geometric mean of its neighbors. By $T\simeq1.345$ it has recovered and size six is suppressed [Fig.~\ref{fig:pattern}(c)]. The allowed lengths have remained the same throughout the evolution.

The earliest cancellation of a size can precede the population of its neighbors, so visible branches need not follow the first local root. We therefore mark the lowest ratio for each length with $S_r\ge0.02$ counts per shot. For size six this excludes an earlier, deeper minimum with $S_6\simeq0.017$. The staggered pulse in Fig.~\ref{fig:pattern}(b) displaces the minima, as we discuss in Sec.~\ref{sec:phase}.

\subsection{Blockade and interference between flip sequences}\label{sec:paths}
Why does blockade organize destructive interference at specific lengths? Consider first the formation of $1\,0^r\,1$ in isolation. For independent resonant spins the two endpoints must flip and the $r$ interior atoms must return to their ground states. The amplitude factorizes,
\begin{equation*}
a_r^{\rm free}(\tau)=(i\sin\tau)^2\cos^r\tau ,
\end{equation*}
so all positive lengths share the same zeros.

Under blockade, creating the two Rydberg endpoints of a fragment dynamically alters the boundary conditions governing its interior. In the six-site example of Fig.~\ref{fig:concept}(a), any of the four interior atoms can initially be excited. Exciting the left endpoint blocks site 2, and exciting the right endpoint blocks site 5. With both endpoints excited, only sites 3 and 4 remain available for the first interior excitation, giving $\ket a$ and $\ket b$, respectively. Consequently, fragmentation histories in which the endpoints form at different times allow different sequences of interior flips before converging on the same final state $1\,0^r\,1$.

A history is an ordered sequence of allowed flips, each of which splits a fragment or joins two neighboring fragments.
In the PXP configuration graph each vertex is an allowed bitstring and each edge is a single allowed flip.
For the isolated $(r+2)$-site PXP cluster, let $\ket{F_r}=\ket{1\,0^r\,1}$, $\ket v=\ket{0^{r+2}}$, and $A_r=-H_{P,r+2}/g$.
Since each edge has unit weight, powers of $A_r$ count walks, while the propagator fixes their signs,
\begin{align}
 a_r^{(0)}(\tau)&=\bra{F_r}e^{iA_r\tau}\ket v
 =\sum_{\ell\ge1}\frac{(-1)^\ell\tau^{2\ell}}{(2\ell)!}W_{2\ell},
 \label{eq:walk}\\
 W_k&=\bra{F_r}A_r^k\ket v .\notag
\end{align}
We denote the $n$th positive zero of $a_r^{(0)}$ by $\tau_{r,n}^{(0)}$. Only even walks connect states with zero and two excitations. The two shortest paths create the endpoints in either order and add with the same sign. Four-step walks enter with the opposite sign.

For $r\ge3$, $W_2=2$ for both independent and blockaded spins, but $W_4^{\rm free}=12r+8$ becomes $W_4^{\rm PXP}=12r-8$. An interior site adjacent to an endpoint can flip twice while both endpoints flip once in $12$ time orderings without blockade, but only $4$ when blockade is imposed. Both interior flips must precede the excitation of the adjacent endpoint. The other endpoint can flip at any of four stages. The final pattern remains allowed. These excluded excursions change the interfering amplitudes. The finite-time zeros require higher-order walks.

\begin{figure}[!t]
\centering\includegraphics[width=\columnwidth]{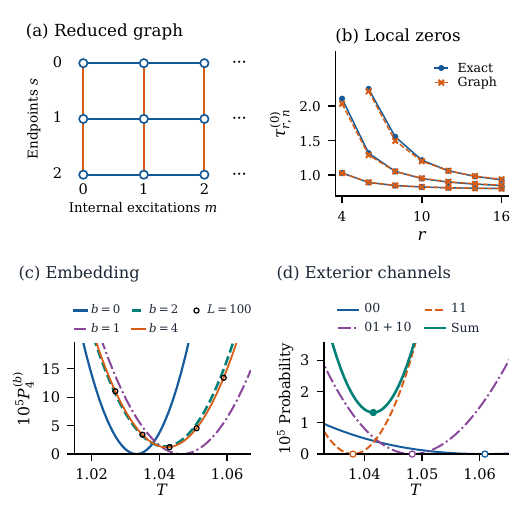}
\caption{\textbf{Blockade organizes the local cancellation.}
(a) Schematic of the grouped configuration graph.
(b) First three positive zeros $\tau_{r,n}^{(0)}$ of the unpulsed isolated-cluster amplitude $a_r^{(0)}(\tau)$, comparing the reduced-graph prediction [Eq.~\eqref{eq:graph}] with exact cluster diagonalization.
(c) Single-quench probability of the central pattern $1\,0000\,1$ with $b$ active sites on either side and in the $L=100$ chain (circles). (d) Contributions to the $b=2$ curve, labeled by the two outermost bits. Open circles mark channel zeros and the filled circle marks the minimum of the sum.}
\label{fig:mechanism}
\end{figure}

Our reduced graph groups configurations by the number of excited endpoints $s=0,1,2$ and interior excitations $m$ [Fig.~\ref{fig:mechanism}(a)].
Each group is replaced by its normalized uniform superposition, retaining endpoint blockade while averaging over position-dependent connectivity. For the set $\mathcal G_{s,m}$ of configurations in a group, this gives
\begin{equation}
 \ket{s,m}=M_{s,m}^{-1/2}\sum_{z\in\mathcal G_{s,m}}\ket z,\quad
 M_{s,m}=|\mathcal G_{s,m}|.
 \label{eq:group}
\end{equation}
If $M_\alpha$ is the group size for $\alpha=(s,m)$ and $E_{\alpha\beta}$ counts allowed connecting flips, the projected adjacency matrix and local amplitude are
\begin{equation}
(B_r)_{\alpha\beta}=\frac{E_{\alpha\beta}}{\sqrt{M_\alpha M_\beta}},\quad
a_r^{\rm red}(\tau)=\langle2,0|e^{iB_r\tau}|0,0\rangle.
\label{eq:graph}
\end{equation}
The couplings are fixed combinatorially without fitting (Appendix~\ref{app:graph}). The projected groups do not form an invariant subspace.

With $s$ excited endpoints and an empty interior, $r-s$ sites are available for the first interior excitation ($r\ge2$). The coupling from $(s,0)$ to $(s,1)$ is therefore $\sqrt{r-s}$. For $r=4$, $\ket{2,1}=(\ket a+\ket b)/\sqrt2$ couples to $\ket{F_4}$ with weight $\sqrt2$. These two paths add constructively. Cancellation in the single quench involves walks of different lengths.

The $O(r)$-dimensional $B_r$ resums repeated excursions and reproduces the first two nonzero walk weights. It predicts first isolated-cluster zeros for even $r=4$--$16$ within $0.003$ in dimensionless time [Fig.~\ref{fig:mechanism}(b)]. Errors generally grow for later zeros because the projection averages over positions within a group. Related graph projections occur in scar dynamics \cite{Turner2018b,Desaules2022}. Here they predict endpoint-conditioned fragment formation.

\subsection{From local cancellations to inclusive yields}\label{sec:embedding}
In a larger array, measuring a local fragment via the projector $\Pi_{r,j}=(\ket{1\,0^r\,1}\bra{1\,0^r\,1})_{j,\ldots,j+r+1}$ traces over the surrounding atoms. Because distinct final configurations of the exterior environment add incoherently in probability, the measured probability can vanish only if all environmental channels vanish simultaneously. We quantify this effect by embedding the $(r+2)$-site target region at the center of a larger chain with $b$ active buffer sites on each side [Fig.~\ref{fig:mechanism}(c)]. With $M=r+2+2b$ and $U_M(T)=\exp(-iH_{P,M}T/g)$, the probability of the central pattern is
\begin{equation}
 P_r^{(b)}(T)=\sum_e\left|\langle F_r,e|U_M(T)|0^M\rangle\right|^2 ,
 \label{eq:embedding}
\end{equation}
where $e$ runs over compatible exterior strings.

For $b=1$, Rydberg blockade forces the two buffer sites immediately adjacent to $\ket{F_r}$ to end in $\ket0$. They can still flip earlier, shifting the size-four zero from $T\simeq1.033$ to $1.047$. For $b=2$, the two outermost atoms can each end in either state. The four exterior strings give three distinct zero times, since reflection pairs $01$ with $10$ [Fig.~\ref{fig:mechanism}(d)].

The spread of these zeros determines the remaining probability. If each channel amplitude $a_e(T)=\langle F_r,e|U_M(T)|0^M\rangle$ has a simple zero at $T_e$ and the zeros are close, then
\begin{equation*}
 P_r^{(b)}(T)\simeq\sum_e w_e(T-T_e)^2,\qquad w_e=|a'_e(T_e)|^2 .
\end{equation*}
The minimum occurs near the weighted mean $\bar T=\sum_e w_e T_e/\sum_e w_e$ and its depth is set by $\sum_e w_e(T_e-\bar T)^2$. For size four, adding four sites per side already reproduces the central dip in the 100-site chain. This rapid convergence permits a local description of the cancellation.

The measured yield also depends on where the fragment forms. Let $p_r^\infty$ denote the probability of $1\,0^r\,1$ at a fixed position in the infinite PXP chain. For fixed $r$ there are $N_p=L-r-1>0$ internal placements in an open chain. Summing their projectors gives
\begin{align}
D_r&=N_p\,p_r^{\rm int}+D_r^{\rm edge},\nonumber\\
p_r^{\rm int}&=\frac{1}{N_p}\sum_{j=1}^{N_p}\langle\Pi_{r,j}\rangle
=p_r^\infty+O(N_p^{-1}).
\label{eq:boundary}
\end{align}
Here $D_r^{\rm edge}$ counts fragments that include an edge marker. At fixed time the effect of a boundary decays exponentially beyond the propagation distance \cite{Lieb1972,Bravyi2006}. The two boundary regions and their tails contribute $O(1)$ to the sum, hence $O(1/N_p)$ to its mean.

Near a cancellation the leading term can be so small that the ends account for much of the measured yield. Even at $L=100$ they supply $57\%$ of $D_4$ at the minimum in Fig.~\ref{fig:pattern}(a). The same experimental snapshots can be analyzed with or without the end fragments, allowing this effect to be separated from the response of the interior.

\section{Phase modulation of quantum fragmentation}\label{sec:phase}
The single quench already creates a coherent superposition of ways to form a fragment. By changing the relative phases of the intermediate configurations at fixed populations, we can modulate how these paths interfere when the drive resumes.

\subsection{Phase sensitivity of fragment yields}\label{sec:coherence}
To see how quantum interference governs the inclusive yield, we expand the prepared state in the computational basis as $c_a=\langle a|U(\tau_1)|0^L\rangle$ with staggered charge $q_a$ defined by $Q_s\ket a=q_a\ket a$, giving
\begin{equation}
D_r(\phi)=\sum_f C_r(f)
\left|\sum_a U_{fa}(\tau_2)e^{i\phi q_a}c_a\right|^2.
\label{eq:interference}
\end{equation}
Here $U_{fa}(\tau_2)=\langle f|U(\tau_2)|a\rangle$ and $A_{fa}=U_{fa}(\tau_2)c_a$ in Fig.~\ref{fig:concept}(a). Each matrix element $U_{fa}(\tau_2)$ sums the amplitudes of all allowed splitting and joining histories connecting configuration $a$ to final bitstring $f$. Only histories reaching the same $f$ interfere. Distinct strings contribute probabilities weighted by $C_r(f)$.

We group the amplitudes by staggered charge, $\mathcal A_f(q)=\sum_{a:q_a=q} A_{fa}$. Averaging uniformly over $\phi\in[0,2\pi)$ then gives
\begin{align}
 \overline D_r&=\sum_f C_r(f)\sum_q |\mathcal A_f(q)|^2,\label{eq:angleaverage}\\
 D_r(0)-\overline D_r&=2\sum_f C_r(f)\sum_{q<q'}\mathrm{Re}\!\left[\mathcal A_f(q)\mathcal A_f(q')^*\right].
 \label{eq:cross}
\end{align}
Averaging removes cross terms between distinct charges and retains coherence within each sector. The intermediate populations and blockade constraints are unchanged. A diagonal intermediate state, or a model with phase-independent transition rates between configurations \cite{Lesanovsky2013,Marcuzzi2014}, would give no phase response.

We test this distinction by exact evolution of $L=14$ atoms with the pulse applied at $\tau_1=0.15$. At the single-quench minimum of $\mathcal R_4$, interference between charges cancels about $99\%$ of $\overline D_4$. The ratio formed from the phase-averaged counts rises from $0.013$ to $0.83$ at this time. Even after reoptimizing the readout time over $0.85\le\tau_2\le1.20$, the minimum is $0.44$. Thus a measurement that retains only fragment lengths can reveal coherence between the configurations from which the fragments formed.

In a separate test, we hold $\phi$ fixed, apply an additional phase $e^{i\theta\hat K}$, and average the counts uniformly over $\theta\in[0,2\pi)$. This removes coherence between different excitation numbers while preserving interference within each sector. At $\tau_2=0.99$, changing $\phi$ from zero to $3\pi/8$ still lowers $D_4$ from $0.133$ to $0.038$. Minimizing the ratio of these averaged counts over the same readout interval for each phase gives $0.664$ and $0.165$, respectively.

Spatial averaging is also important. As a control, we give the two halves of a 100-site chain opposite phases of magnitude $3\pi/8$. This pulse and the staggered one produce comparably deep minima at the center. Only the staggered pattern repeats the same local phase contrast throughout the chain. The minimum ratio in the full histogram is $0.58$ for the two halves and $0.0046$ for the staggered pulse (Appendix~\ref{app:checks}).

\begin{figure*}[t]
\centering\includegraphics[width=.97\textwidth]{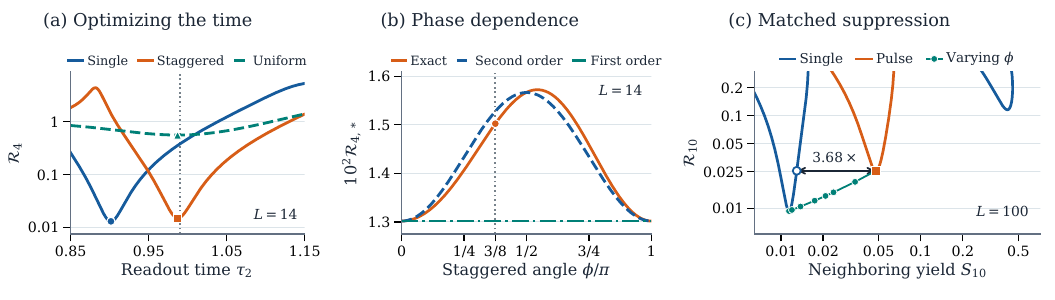}
\caption{\textbf{Timing, depth, and neighboring yield.}
(a) Exact size-four ratios for $L=14$ after a single quench or a staggered or uniform pulse with $\phi=3\pi/8$ at $\tau_1=0.15$. Symbols mark the minima. The vertical line marks $\tau_2=0.99$.
(b) The minimum $\mathcal R_{4,*}$ as a function of the staggered phase, compared with the expansion in the preparation time.
(c) Size ten in the $L=100$ chain for $0.60\le T\le1.95$. The green points follow one minimum as the pulse angle increases from zero to $3\pi/8$ at $\tau_1=0.60$. The horizontal arrow compares the pulsed yield with the largest single-quench yield at equal or stronger suppression. All panels use the PXP model.}
\label{fig:visibility}
\end{figure*}

\subsection{Phase dependence of the reduced graph}\label{sec:phasegraph}
The two configurations in Fig.~\ref{fig:concept}(a) belong to the same group $(s,m)=(2,1)$ but have staggered charges $+1$ and $-1$. The pulse therefore changes their contribution to the return step to
\begin{equation}
\bra{F_4}A_4 e^{i\phi Q_s}\ket{2,1}
=\frac{e^{i\phi}+e^{-i\phi}}{\sqrt2}=\sqrt2\cos\phi .
\label{eq:return}
\end{equation}
For the isolated six sites, reflection gives $A_{fa}=A_{fb}$ for arbitrary drive times, so these two terms in the full amplitude sum to $2A_{fa}\cos\phi$. Preparing either configuration requires at least three flips, so these terms first enter at order $\tau_1^3$. The term linear in $\tau_1$ comes from singly excited configurations (Sec.~\ref{sec:timing}). To treat all paths, we resolve each group by its charge $q$ at the pulse.

Let $\mathcal Q_q$ project onto $Q_s=q$. The number of walks with $\ell$ flips before the pulse, intermediate charge $q$, and $k$ flips afterwards is
\begin{equation}
 W_{k\ell}(q)=\bra{F_r}A_r^k\mathcal Q_q A_r^\ell\ket v .
 \label{eq:tagged}
\end{equation}
Expanding the two propagators gives the exact isolated amplitude
\begin{equation}
 a_r(\tau_1,\tau_2,\phi)=\sum_{k,\ell\ge0}\frac{(i\tau_2)^k(i\tau_1)^\ell}{k!\,\ell!}
 \sum_q e^{iq\phi}W_{k\ell}(q).
 \label{eq:tagamp}
\end{equation}
At $\phi=0$, summing over $q$ gives $W_{k+\ell}$ and recovers Eq.~\eqref{eq:walk} at $T=\tau_1+\tau_2$.

Projecting onto the groups $(s,m,q)$ preserves every two- and four-step count for any pulse placement but approximates longer walks (Appendix~\ref{app:graph}). For $\tau_1=0.15$ and $\phi=3\pi/8$, the graph predicts the shift of the first isolated size-four zero to within $10^{-4}$. For the longer preparation in Table~\ref{tab:roots} the four shifts agree with the exact isolated shifts within $3.7\%$.

\begin{figure*}[t]
\centering\includegraphics[width=.89\textwidth]{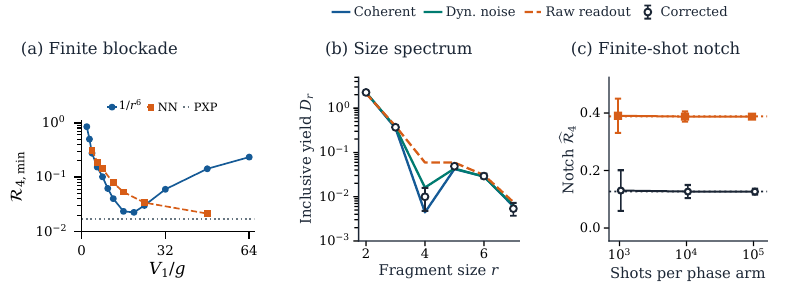}
\caption{\textbf{Finite blockade and reconstruction of the size-four minimum.} All panels use $\tau_1=0.15$ and $\phi=3\pi/8$. (a) Minimum inclusive ratio $\mathcal R_{4,\min}$ within $0.85\le\tau_2\le1.2$ for nearest-neighbor (NN) and full $1/r^6$ van der Waals models at $L=10$ and $\Delta=0$. All minima satisfy $S_4\ge0.02$. The dotted line marks the PXP limit. (b),(c)
Full $L=14$ Rydberg dynamics at $(V_1/g,\Delta/g,\tau_2)=(12.1,0,0.998)$, including a $110\text{-ns}$ phase-mask window. (b) Inclusive fragment spectra and the mitigated estimate from $10^4$ shots with 95\% bootstrap intervals. (c) Mean and single-experiment standard deviation of the mitigated ratio $\widehat{\mathcal R}_4$ across $200$ independent synthetic experiments. Dotted lines give the modeled raw and pre-readout values.}
\label{fig:noise}
\end{figure*}

\subsection{Timing and depth of a minimum}\label{sec:timing}
A short preparation separates changes in timing and depth. For even $r$, reflection and excitation parity keep the isolated amplitude in Eq.~\eqref{eq:tagamp} real (Appendix~\ref{app:graph}). At a simple zero $\tau_{r,n}^{(0)}$ the amplitude has a nonzero slope, while the probability has zero slope.

At $\tau_1=0$, differentiating the first propagator creates one excitation \emph{before} the pulse. Reflection pairs sites on opposite sublattices with equal matrix elements, so their phase factors average to $\cos\phi$. Differentiating the second propagator creates the excitation after the pulse. Thus $\partial_{\tau_1}a_r=\cos\phi\,\partial_{\tau_2}a_r$ at $\tau_1=0$. Following the zero at fixed $\phi$ gives $d\tau_2^*/d\tau_1=-(\partial_{\tau_1}a_r)/(\partial_{\tau_2}a_r)$ and hence
\begin{equation}
\tau_{2,r,n}^*(\phi)=\tau_{r,n}^{(0)}-\tau_1\cos\phi+O(\tau_1^2).
\label{eq:pra_phase_root}
\end{equation}
For odd $r$ the amplitude can be complex, so one real time variable need not suffice to reach a zero.

The inclusive probabilities have the same first-order time shift. In the PXP model, removing the factor $i^{k(f)}$ from each unpulsed amplitude makes it real, where $k(f)$ counts the excitations in $f$. The real part of the one-flip phase advances the effective time to $\tau_2+\tau_1\cos\phi$. Its imaginary part first affects probabilities at second order, together with the two-flip terms.

A superscript $0$ denotes single-quench values. Suppose $\mathcal R_r^0$ has a nondegenerate minimum at total drive time $T_0$ with $S_r^0(T_0)>0$. Following this branch with $\epsilon=\tau_1^2\sin^2\phi$ gives
\begin{align}
 \tau_{2,*}&=T_0-\tau_1\cos\phi+\epsilon c_{\tau,r}+O(\tau_1^3),\nonumber\\
 \mathcal R_{r,*}&=\mathcal R_r^0(T_0)+\epsilon c_{R,r}+O(\tau_1^3),\label{eq:response}\\
 S_{r,*}&=S_r^0(T_0)+\epsilon c_{S,r}+O(\tau_1^3).\nonumber
\end{align}
Appendix~\ref{app:graph} gives the three coefficients. A positive $c_{R,r}$ makes the dip shallower.

For $L=14$ we can check the expansion by exact evolution. At $\tau_1=0.15$ and $\tau_2=0.99$, changing $\phi$ from zero to $3\pi/8$ reduces $D_4$ from $0.04945$ to $0.00179$, a factor of about 28. The single quench has already passed its minimum. Optimizing the times separately gives minimum ratios of $0.013$ without the pulse and $0.015$ with it [Fig.~\ref{fig:visibility}(a)]. A uniform pulse places the minimum at nearly the same time as the staggered pulse but raises the ratio to $0.56$.

We choose $\tau_1=0.15$ because the displacement spans several widths of the dip while the second-order expansion remains accurate [Fig.~\ref{fig:visibility}(b)]. Setting $\tau_{2,*}=0.99$ in Eq.~\eqref{eq:response} gives $\phi\simeq0.38\pi$, close to our choice $3\pi/8$. The shift is $0.086$ for $L=14$ and $0.085$ for $L=100$, despite the different depths. In terms of the total drive time $T$, the leading shift relative to the single quench is $\tau_1(1-\cos\phi)$.

\subsection{Phase control of neighboring yields}\label{sec:yields}
A time shift preserves the curve of $\mathcal R_r$ versus $S_r$ over the common time range. We therefore compare neighboring yields at matched suppression for size ten [Fig.~\ref{fig:visibility}(c)]. A chain of $L=100$ provides 89 internal placements, compared with three at $L=14$. We increase $\tau_1$ to $0.60$ to allow more flips before the pulse. As the phase increases along the green curve, the dip becomes shallower while sizes nine and eleven become more abundant.

At $\phi=3\pi/8$ this minimum reaches $\mathcal R_{10}=2.54\%$. Over all single-quench times with equal or stronger suppression in $0.60\le T\le1.95$, the largest $S_{10}$ is $13.0$ per $10^3$ shots. The pulse gives $47.8$, or $3.68$ times this yield [horizontal arrow in Fig.~\ref{fig:visibility}(c)]. The phase thus changes the trade-off between suppression and neighboring yield. Table~\ref{tab:roots} in Appendix~\ref{app:checks} compares four such branches.

\section{Experimental visibility}\label{sec:noise}
Observing a dark fragment size requires that the suppression survive finite blockade, long-range interactions, and decoherence. We examine these effects for size four and ask whether the dip can be resolved with imperfect readout and a finite number of shots.

\subsection{Finite blockade and van der Waals interactions}\label{sec:tails}
Figure~\ref{fig:noise}(a) compares Eq.~\eqref{eq:ryd} and its nearest-neighbor truncation at $L=10$ for an instantaneous pulse. With nearest-neighbor interactions only, increasing $V_1/g$ approaches the PXP cancellation. In the full $1/r^6$ model, $V_2=V_1/64$ grows simultaneously, introducing diagonal phases that eventually raise the minimum. Intermediate tails can instead deepen it. Thus blockade leakage and long-range phase accumulation compete to determine visibility.

\subsection{Dissipation and finite-shot reconstruction}\label{sec:readout}
To assess experimental feasibility, we simulate the full Rydberg Hamiltonian [Eq.~\eqref{eq:ryd}] subject to spontaneous decay and local Markovian dephasing (Appendix~\ref{app:counting}). We also model independent, asymmetric single-site readout errors that misidentify $\ket0\to 1$ with probability $\alpha=0.01$ and $\ket1\to 0$ with probability $\beta=0.02$. These noise scales are illustrative. In particular, we use the Markovian rate $\gamma_\varphi$ as a proxy for Ramsey dephasing.

To avoid overfitting to a specific chain length, we select the operating parameters $(V_1/g,\Delta/g,\tau_2)=(12.1,0,0.998)$ by optimizing the coherent $L=10$ size-four ratio and then hold them fixed when evaluating $L=12$ and $14$. Both the $\phi=0$ and $\phi=3\pi/8$ settings include the same $110\text{-ns}$ drive-off window ($\Omega=0$) for the phase gate, during which van der Waals interactions and dissipation remain active.

At $L=14$, adding relaxation and dephasing during the evolution raises the size-four ratio from its coherent value $\mathcal R_4\simeq0.036$ to $0.127$, and raw readout errors further degrade it to $0.388$ [Fig.~\ref{fig:noise}(b)].
Because single-site readout errors act independently after the quantum evolution, we can mitigate detector bias using local linear inversion (Appendix~\ref{app:counting}) at the cost of amplified sampling variance. This postprocessing corrects for classical assignment bias but cannot undo decoherence incurred during the dynamical evolution.
Our synthetic data analysis processes complete bitstrings without postselection and estimates $\hat\alpha$ and $\hat\beta$ from an independent calibration dataset.

With $10^4$ shots per phase, mitigation resolves the size-four dip at $\phi=3\pi/8$ in the simulated spectrum [Fig.~\ref{fig:noise}(b)]. The 95\% bootstrap intervals in Appendix~\ref{app:counting} give $D_4<S_4$ at this phase and $D_4(3\pi/8)<D_4(0)$ at fixed readout time. Resolving a dip requires fewer shots than measuring its depth precisely [Fig.~\ref{fig:noise}(c)].

\section{Conclusions and outlook}\label{sec:conclusion}
We have shown that Rydberg blockade organizes many-body fragmentation pathways to produce dark fragment sizes in the inclusive bitstring statistics of an atom array, even in a single quench. By restricting the order of splitting and recombination, blockade makes the cancellation time depend on fragment length.
The reduced graph captures this dependence, while the spread of cancellation times across exterior configurations explains the finite depth of the minima.
Imprinting a staggered phase modulates the interference between these histories and shifts the minima. In the ideal PXP chain, the pulse can also increase the neighboring yield at a given suppression.
Finally, our open-system, finite-shot simulations demonstrate that the size-four dip and its phase dependence remain resolvable with calibrated readout mitigation without postselection.
Dark fragment sizes thus offer a direct statistical signature of pathway interference in constrained many-body quantum dynamics.

The present study may be extended to square arrays, where a fragment would be a maximal cluster of ground-state atoms connected by nearest-neighbor bonds. Its area is the number of sites it contains. Since clusters of the same area can have different shapes, blockade can constrain their splitting and recombination in different ways. Can interference then selectively suppress certain shapes, and would this suppression remain visible after summing over all shapes of a given area? We leave these questions for future study.

\begin{acknowledgments}
We thank Prof.~Shi-Liang Zhu for helpful discussions.
This work was supported by the National Natural Science
Foundation of China (Grant Nos.~12375013 and 12547109)
and by the Guangdong Provincial Quantum Science Strategic
Initiative (Grant No.~GDZX2503008).
\end{acknowledgments}
\Needspace{7\baselineskip}
\appendix
\section{Graph walks and phase dependence}\label{app:graph}
For $r\ge2$ and a fixed endpoint configuration with $s=0,1,2$ excited endpoints and $m$ interior excitations, exclusion permits $N_{s,m}=\binom{r-s-m+1}{m}$ bitstrings. Endpoint degeneracy gives $M_{s,m}=\binom{2}{s}N_{s,m}$. Each configuration with $m+1$ interior excitations has $m+1$ removal edges, and endpoint flips contribute $2N_{s+1,m}$ edges. Projecting onto the uniform group states yields
\begin{equation}
\begin{aligned}
(B_r)_{(s,m),(s,m+1)}&=(m+1)\sqrt{N_{s,m+1}/N_{s,m}},\\
(B_r)_{(s,m),(s+1,m)}&=\sqrt{2N_{s+1,m}/N_{s,m}}.
\end{aligned}
\label{eq:pra_couplings}
\end{equation}
Empty groups are omitted. Spatially varying interior connectivities prevent exact closure.

\emph{Projection with a pulse.} In this appendix we write $u=\tau_1$, $x=\tau_2$, and $A=A_r$. Let $V$ contain the normalized uniform states of the nonempty groups $(s,m,q)$ as columns. The projected amplitude is
\begin{equation}
 \widetilde a_r=\bra{F_r}V e^{ix V^\dagger A V}
 e^{i\phi V^\dagger Q_s V}e^{iu V^\dagger A V} V^\dagger\ket v .
 \label{eq:phasegraph}
\end{equation}
Each group has a definite charge, so $[VV^\dagger,\mathcal Q_q]=0$ and the pulse is represented exactly. Since resolving $q$ changes the projection even at $\phi=0$, we measure each shift from the unpulsed zero of the same graph.

For four-step walks we check the first two flips from $\ket v$ and the last step back from $\ket{F_r}$. Both states and their one-flip images are uniform within each group. After two flips,
\begin{equation*}
 A^2\ket v=(r+2)\ket v+2\sum_{j-i>1}\ket{i,j},
\end{equation*}
where $i,j$ are the excited sites. Inserting $\mathcal Q_q$ after step one preserves uniformity because the pair charge fixes the number of possible first sites with charge $q$. Thus the projection preserves the two- and four-flip weights for any pulse placement. Longer walks can distinguish sites within a group.
For $r=4$, the 40 four-step walks have charges $0,+2,-2$ after two flips with multiplicities $28,6,6$. Hence
\begin{equation}
 \sum_q e^{iq\phi}W_{22}(q)=28+12\cos(2\phi).
 \label{eq:fourpaths}
\end{equation}
\emph{Isolated zero.} Excitation parity reverses the sign of $A$ and leaves $\ket v,\ket{F_r}$ unchanged, so $a_r(u,x,\phi)^*=a_r(u,x,-\phi)$. For even $r$, reflection reverses $Q_s$ and preserves both states, making $a_r$ real. Since $A\ket v$ has charges $\pm1$,
\begin{align*}
 \partial_u a_r(0,x,\phi)
 &=i\bra{F_r}e^{ixA}e^{i\phi Q_s}A\ket v\\
 &=i\cos\phi\,\bra{F_r}e^{ixA}A\ket v=\cos\phi\, (a_r^{(0)})'(x).
\end{align*}
For a uniform pulse the factor is $e^{i\phi}$. A real time shift then generally leaves an imaginary amplitude $iu\sin\phi\, (a_r^{(0)})'(\tau_{r,n}^{(0)})$ at a simple zero.

\emph{Response of the full chain.} Write the amplitude of $z$ as $i^{k(z)}b_z$. In this basis the ideal drive is $e^{xG}$ with real antisymmetric generator $G$ ($+1$ for raising, $-1$ for lowering). For the vacuum vector $v_L$, define
\begin{align*}
 a(x)&=e^{xG}v_L,\quad w(x)=e^{xG}Q_sGv_L,\\
 h_L(x)&=e^{xG}(1-Q_s^2/2)G^2v_L.
\end{align*}
Expand $b=e^{xG}e^{i\phi Q_s}e^{uG}v_L$. One flip gives $q=\pm1$, while two give $q=0,\pm2$, for which $\cos(q\phi)-\cos^2\phi=\sin^2\phi(1-q^2/2)$. Thus, with $\epsilon=u^2\sin^2\phi$,
\begin{align*}
 \mathrm{Re}\,b&=a(x+u\cos\phi)+\epsilon h_L(x)/2+O(u^3),\\
 \mathrm{Im}\,b&=u\sin\phi\,w(x)+O(u^2).
\end{align*}
It follows that $D_r=D_r^0(x+u\cos\phi)+\epsilon K_r(x)+O(u^3)$, with $K_r(x)=w^TC_rw+a^TC_rh_L$. Expanding Eq.~\eqref{eq:notch} at the shifted time gives
\begin{align}
 B^S_r&=\frac12\left(\frac{K_{r-1}}{D_{r-1}^0}+\frac{K_{r+1}}{D_{r+1}^0}\right),\nonumber\\
 \eta_r&=K_r/S_r^0-\mathcal R_r^0 B^S_r .
 \label{eq:coeff}
\end{align}
Expanding $\partial_x\mathcal R_r=0$ at the displaced minimum gives the coefficients in Eq.~\eqref{eq:response}. With primes denoting time derivatives and all terms evaluated at $T_0$,
\begin{align}
 c_{\tau,r}&=-\frac{(\eta_r)'}{(\mathcal R_r^0)''},\qquad c_{R,r}=\eta_r,\nonumber\\
 c_{S,r}&=S_r^0 B_r^S+c_{\tau,r}(S_r^0)'.
 \label{eq:coeff2}
\end{align}
Since $(\mathcal R_r^0)'(T_0)=0$, the displacement contributes to $c_{S,r}$ when $(S_r^0)'(T_0)\ne0$ but drops out of $c_{R,r}$. For Fig.~\ref{fig:visibility}(b), $c_{\tau,4}\simeq-0.35$ and $c_{R,4}\simeq0.118$. The ratio agrees with exact evolution within $3\times10^{-4}$ over the scan.

\section{Phase patterns and neighboring yields}\label{app:checks}

\emph{Spatial averaging.} In the infinite chain a one-site translation sends $\phi$ to $-\phi$. In the real basis of Appendix~\ref{app:graph} this conjugates the amplitudes and preserves all diagonal probabilities, so Eq.~\eqref{eq:boundary} still holds. For both phase patterns in Sec.~\ref{sec:coherence} ($L=100$, $\tau_1=0.15$), the central probability reaches about $10^{-5}$ over $0.85\le\tau_2\le1.05$. With two uniform halves, the phase changes sign only at the interface. During the second drive, this phase contrast also affects nearby fragments that lie entirely on one side.

\emph{Matched suppression.} For a pulsed minimum $(\mathcal R_r^{\rm p},S_r^{\rm p})$, the gain in neighboring yield relative to a single quench is
\begin{equation}
 G_r=\frac{S_r^{\rm p}}{\displaystyle\max_{T\in I:\,\mathcal R_r^0(T)\le\mathcal R_r^{\rm p}}S_r^0(T)} .
 \label{eq:gain}
\end{equation}
We use $I=[0.60,1.95]$ and require at least one eligible time. Figure~\ref{fig:pattern} selects minima with $S_r\ge0.02$. In Eq.~\eqref{eq:gain} we maximize $S_r^0$ without this lower bound, so Table~\ref{tab:roots} can include different minima. We track each minimum and the nearest isolated zero back to $\phi=0$. Depths and yields refer to the chain.

Extending the single-quench window to $[0.05,3.50]$ leaves the rounded gains unchanged. Counting only internal fragments gives $G_{10}\simeq3.70$. For the shorter preparation $\tau_1=0.15$ at $L=100$, the inclusive gains are only $G_4\simeq1.02$ and $G_{10}\simeq1.12$ on the corresponding branches.

\begin{table}[!htbp]
\caption{\textbf{Displacement and yield at matched suppression.}
For $\tau_1=0.60$, $\Delta T=T(3\pi/8)-T(0)$ gives the shift of a zero in the reduced graph (g) or isolated cluster (iso), or of the nearby minimum at $L=100$. The index $n$ labels the positive unpulsed cluster zero. Arrows follow the chain minimum. The last column gives the gain defined in Eq.~\eqref{eq:gain}.}
\label{tab:roots}
\centering
{\small\setlength{\tabcolsep}{2pt}
\begin{tabular*}{\columnwidth}{@{\extracolsep{\fill}}ccrrrcr@{}}
\toprule
$r$&$n$&$\Delta T_{\rm g}$&$\Delta T_{\rm iso}$&$\Delta T_L$&$\mathcal R_{r,*}$ (\%)&$G_r$\\
\midrule
4&1&0.243&0.238&0.241&$0.40\to0.84$&1.37\\
6&1&0.172&0.173&0.174&$0.25\to0.38$&1.69\\
8&2&0.260&0.254&0.256&$0.44\to0.97$&2.75\\
10&3&0.347&0.335&0.339&$0.94\to2.54$&3.68\\
\bottomrule
\end{tabular*}}
\end{table}
\section{Counting, numerical accuracy, and noise}
\label{app:counting}

\emph{Counting with open boundaries.}
For a string $z$ with $k=k(z)$ excitations, the inert boundary markers give
\begin{equation}
 N=1+k-\sum_{j=1}^{L-1}z_jz_{j+1},\qquad
 \sum_r r C_r=L+2-k.
 \label{eq:sumrules}
\end{equation}
The first identity counts blocks of excitations plus one.
Each endpoint run includes one fixed zero marker.
The vacuum contributes once at size $L+2$, while size $L+1$
is impossible.
For $1\le r\le L$, we count all internal occurrences of
$1\,0^r1$ and add the two boundary indicators
\begin{equation*}
 n_r\prod_{j=1}^{r-1}P_j
 + n_{L-r+1}\prod_{j=L-r+2}^{L}P_j .
\end{equation*}
For independent sites this gives
\begin{equation*}
 D_r^{\mathrm{free}}=(L-r-1)_+\,p^2(1-p)^r+2p(1-p)^{r-1},
\end{equation*}
where $(x)_+=\max(x,0)$.
Thus $(D_r^{\rm free})^2-D_{r-1}^{\rm free}D_{r+1}^{\rm free}=p^4(1-p)^{2r}$ for $2\le r\le L-2$. Conditioning on an excited left endpoint and a nonempty gap gives $p(1-p)^{r-1}$ for $r\ge1$ and $0<p<1$.

For the uniform reference in Fig.~\ref{fig:pattern}(c), the number of allowed strings of length $n$ obeys $\mathcal N_n=\mathcal N_{n-1}+\mathcal N_{n-2}$ with $\mathcal N_{-1}=\mathcal N_0=1$. The two excited endpoints force their exterior neighbors to be empty when present. For $1\le r\le L$ this gives
\begin{equation}
 D_r^{\rm unif}=
  \frac{2\mathcal N_{L-r-1}+\sum_{j=1}^{L-r-1} \mathcal N_{j-2}\mathcal N_{L-j-r-2}}{\mathcal N_L}.
 \label{eq:uniform}
\end{equation}

\emph{Numerical checks.} We use exact PXP evolution in Figs.~\ref{fig:visibility}(a) and \ref{fig:visibility}(b). For the phase average, we evolve the unnormalized charge components separately and sum probabilities before taking ratios. For $L=100$ we use fourth-order matrix product state evolution with paired sites and a singular-value cutoff of $10^{-11}$ for the yield comparison. At $\tau_1=0.15$ the central probabilities agree with exact results through $L=24$, and the size-four test reaches bond dimension 19 at $L=100$. We interpolate the counts and check extrema and interval boundaries. Halving the time step from $0.005$ changes the minimum ratios in Table~\ref{tab:roots} by less than $10^{-6}$.

\emph{Dynamical noise.}
For Fig.~\ref{fig:noise}(b),(c), we integrate
\begin{equation}
 \dot\rho=-i[H_R,\rho]
 +\gamma_1\sum_j\mathcal D[\sigma_j^-]\rho
 +2\gamma_\varphi\sum_j\mathcal D[n_j]\rho ,
 \label{eq:master}
\end{equation}
where $\sigma_j^-=\ket0_j\bra1$ and $\mathcal D[O]\rho=O\rho O^\dagger
-\{O^\dagger O,\rho\}/2$.
An isolated, undriven atom loses coherence at rate $\gamma_1/2+\gamma_\varphi$. To model Ramsey dephasing in the Markov approximation we set
\[
 \gamma_1=\frac{1}{T_1},\qquad \gamma_\varphi=\frac{1}{T_2^*}-\frac{\gamma_1}{2}.
\]
The illustrative parameters $g=2\pi\times0.605\,\mu\mathrm{s}^{-1}$~\cite{Xiang2026}, $T_1=50\,\mu\mathrm{s}$, and $T_2^*=12.8\,\mu\mathrm{s}$~\cite{Senoo2026} come from different platforms.
Decay returns the atom to $\ket0$. We omit loss, leakage, correlated noise and addressing errors.
The drive-off $110$-ns mask retains interactions and dissipation,
giving $0.412\,\mu\mathrm{s}$ total duration.
We sum the zero- and one-jump contributions deterministically and sample those with more jumps, checking against direct integration on small chains.

\emph{Readout and statistical uncertainty.}
For a measured bit $y$, we estimate $n$ and $P=1-n$ using \cite{Bravyi2021}
\begin{equation}
\widetilde n(y)=\frac{y-\alpha}{1-\alpha-\beta},\quad
\widetilde P(y)=\frac{1-\beta-y}{1-\alpha-\beta}.
\label{eq:readout}
\end{equation}
For known independent error rates, products of these estimators give unbiased yields even though corrected counts can be negative. We estimate $\alpha$ and $\beta$ from $10^5$ known-ground and $10^5$ known-excited bits, respectively, assuming ideal labels. Both finite calibration and taking the ratio of corrected means can bias $\widehat{\mathcal R}_4$.

To preserve correlations, we bootstrap whole strings separately for each phase and share each resampled pair of calibration rates across both phases. For $10^4$ shots per phase in Fig.~\ref{fig:noise}(b), we obtain 95\% bootstrap intervals for the corrected differences (in counts per shot),
\begin{align*}
D_4(3\pi/8)-S_4(3\pi/8)&\in[-0.133,-0.114],\\
D_4(0)-D_4(3\pi/8)&\in[0.037,0.053].
\end{align*}
The interval for $\mathcal R_4$ misses its pre-readout value in this trial and covers it in $93\%$ of 200 independent trials. The intervals include measurement and calibration uncertainties but exclude propagation errors.

\end{document}